\documentclass[journal]{IEEEtran}

\usepackage[T1]{fontenc}
\usepackage{lmodern}
\usepackage{amsmath,amssymb}

\usepackage{amsthm}
\usepackage{booktabs}
\usepackage{cite}
\usepackage[hidelinks]{hyperref}

\newtheorem{theorem}{Theorem}
\newtheorem{lemma}[theorem]{Lemma}
\theoremstyle{definition}
\newtheorem{example}[theorem]{Example}
\theoremstyle{remark}
\newtheorem{remark}[theorem]{Remark}

\newcommand{\agr}{\operatorname{agr}}
\newcommand{\supp}{\operatorname{supp}}
\newcommand{\E}{\mathbb{E}}
\newcommand{\Prb}{\Pr}

\begin{document}

\title{The Exact Alphabet Threshold for Positive-Rate Traceability Codes}

\author{Hong-Bin~Chen%
\thanks{Department of Applied Mathematics, National Chung Hsing University, Taichung, Taiwan. (hbchen@nchu.edu.tw)}}

\maketitle

\begin{abstract}
Traceability codes were introduced by Chor, Fiat, and Naor for traitor tracing in broadcast encryption and combinatorial fingerprinting: a $t$-traceable code guarantees that nearest-neighbor decoding under the Hamming metric always identifies at least one member of any coalition of at most $t$ traitors from any forged descendant word. While a classic minimum-distance criterion yields positive-rate $t$-traceability codes whenever the alphabet size satisfies $q > t^2$, Barg and Kabatiansky asked whether positive-rate codes exist in the range $t+1 \le q \le t^2$. Blackburn, Etzion, and Ng proved existence for all $q \ge t^2 - \lceil t/2 \rceil + 1$, leaving open both the converse and the boundary alphabet $q = t^2 - t/2$ for even $t$. In this paper, we resolve this question by establishing that for every fixed coalition strength $t \ge 3$, the exact smallest alphabet admitting positive-rate $t$-traceability codes is $q_t = t^2 - \lfloor t/2 \rfloor$. Specifically, for every $q < q_t$, the asymptotic rate is zero and any $t$-traceable code of prescribed positive relative minimum distance has cardinality bounded independently of its length; for every $q \ge q_t$, we construct positive-rate $t$-traceable codes with polynomial-time setup and single-message encoding. Both directions are governed by a coordinate-level local score whose uniform expectation changes sign precisely at $q_t$.
\end{abstract}

\begin{IEEEkeywords}
Combinatorial fingerprinting, Hamming metric, positive-rate threshold, Ramsey theory, traceability codes, traitor tracing.
\end{IEEEkeywords}

\section{Introduction}
\IEEEPARstart{I}{n} a combinatorial fingerprinting system, a coalition of users may forge a descendant word by retaining at each coordinate the symbol of any one of its members. Two standard tracing guarantees govern recovery from such a descendant: in an \emph{identifiable-parent-property} (IPP) code~\cite{HLLT98}, all possible parent coalitions of size at most $t$ share a common member; in a \emph{$t$-traceability} code~\cite{CFN,CFNP}, nearest-neighbor decoding under the Hamming metric must always point to an actual traitor---in particular, a tie between an outsider and a closest parent constitutes a tracing failure. Barg and Kabatiansky~\cite{BK} constructed positive-rate IPP codes with efficient identification and asked whether positive-rate $t$-traceability codes exist in the range $t+1 \le q \le t^2$.

The upper endpoint $q = t^2$ stems from a minimum-distance criterion due to Chor, Fiat, and Naor~\cite{CFN} and Staddon, Stinson, and Wei~\cite{SSW}: if any two distinct codewords agree in fewer than $n/t^2$ coordinates, then an outsider agrees with any descendant in fewer than $n/t$ coordinates, whereas some parent agrees in at least $n/t$. For $q > t^2$, random uniform words have expected pairwise agreement $n/q < n/t^2$, so concentration yields positive-rate codes. At and below $q = t^2$, bounding pairwise agreements alone discards information about the coordinate choices available to a descendant. In the combinatorial setting, Chen and Chen~\cite{CC23} first shifted attention beyond pairwise minimum distance by incorporating multi-word common intersections, that is, coordinates where all coalition members share the same symbol, to obtain a weaker sufficient condition for $t$-traceability (see also~\cite{FCS07} for an earlier condition restricted to linear codes). While their criterion captures the extreme case of unanimous symbol multiplicity, in the fixed-alphabet regime we extend this multiplicity perspective to arbitrary partial symbol multiplicities $N_b$ coupled directly with the outsider's symbol at each coordinate. Kabatiansky~\cite{K} proved positive rate for ternary $2$-traceability codes, and Blackburn, Etzion, and Ng~\cite{BEN} established positive rate for $q \ge t^2 - \lceil t/2 \rceil + 1$ via a probabilistic argument, leaving open both the converse and the gap for even $t$. Ge and Shangguan announced positivity across the remaining interval, but withdrew their preprint after an error in Lemma~2.6 was identified~\cite{GS}.

For $t$-traceability codes in the dual regime of fixed length $n$ and growing alphabet $q \to \infty$, Blackburn, Etzion, and Ng~\cite{BEN} proved $M(n,q,2) = O_n(q^{\lceil n/4\rceil})$ and conjectured $M(n,q,t) = O_{n,t}(q^{\lceil n/t^2\rceil})$; this conjecture was established for $t = 3$ by Shangguan, Ma, and Ge~\cite{SMG18}, for $t = 4$ by Chang and Hsu~\cite{CH26}, and recently resolved in full for all $t$ by Chen~\cite{C26}. Among closely related $q$-ary fingerprinting codes, Liu, Ma, and Shangguan~\cite{LMS24} determined the exact fixed-length asymptotic limits of $q$-ary frameproof codes, while Ge, Shangguan, and Wang~\cite{GSW19} derived upper bounds for separating hash families. Under relaxed or noisy tracing models, Gu, Vorobyev, and Miao~\cite{GVM24} introduced secure codes with list decoding to analyze rate--traceability trade-offs across frameproof, separable, and complete-traceability codes, and Egorova, Fern\'andez, Kabatiansky, and Miao~\cite{EFKM20} together with Vorobyev~\cite{V23} established positive-rate existence and optimal rate scaling for complete-traceability multimedia fingerprinting codes under averaging attacks and adversarial noise.

Traceability \emph{codes} (subsets of $[q]^n$ traced via Hamming agreement with descendants) should also be distinguished from the related but structurally different \emph{traceability schemes} and \emph{parent-identifying set systems}, which model key-distribution families traced via subset intersections rather than coordinatewise Hamming distance. In that parallel set-system setting, positive-rate existence and probabilistic constructions have likewise been developed via forbidden configurations~\cite{GCKM19}, Gilbert--Varshamov-type effective-rate bounds for non-binary traceability set systems~\cite{EFK20}, and the algorithmic Lov\'asz Local Lemma~\cite{FLM23}.

Turning to $q$-ary $t$-traceability codes in the regime where both the alphabet size $q$ and the maximum coalition size $t$ are fixed while the length $n$ grows, we determine the exact smallest alphabet admitting exponentially many codewords. Throughout, logarithms measuring code rate have base $q$.

Let $[q]$ be an alphabet of size $q \ge 2$. For a nonempty set $P \subseteq [q]^n$, a \emph{descendant} of $P$ chooses at each coordinate a symbol appearing there in $P$. A code $C \subseteq [q]^n$ is \emph{$t$-traceable} if, for every $P \subseteq C$ with $1 \le |P| \le t$, every descendant $z$ of $P$, and every $x \in C \setminus P$, some $y \in P$ satisfies $\agr(y,z) > \agr(x,z)$, where $\agr$ counts equal coordinates. Write $M(n,q,t)$ for the maximum cardinality of a $q$-ary $t$-traceable code of length $n$.

\begin{theorem}\label{thm:main}
Let $t \ge 3$ and set $q_t = t^2 - \lfloor t/2 \rfloor$. If $q < q_t$, then $\lim_{n\to\infty} n^{-1}\log_q M(n,q,t) = 0$. Moreover, for every $\delta > 0$, any $t$-traceable code over $[q]$ with relative minimum distance at least $\delta$ has size bounded by a constant depending only on $t,q,\delta$. If $q \ge q_t$, there exist $t$-traceable codes of positive asymptotic rate for which setup and encoding of a single message take time polynomial in $n$ (for fixed $t,q$).
\end{theorem}

For odd $t$, the constructive side matches the sufficient alphabet size of Blackburn, Etzion, and Ng~\cite{BEN}, and the converse establishes its necessity. For even $t$, the smallest positive-rate alphabet is one smaller than their bound. At $t = 2$, the threshold is $q = 3$~\cite{BEN,K}: the coordinatewise majority of any three binary words is a descendant of each of their pairs, whose three-way intersection is empty.

Our converse tracks a local score measuring an outsider's agreement advantage over the average parent. Because a positive average advantage does not by itself identify which parent is closest, we combine a symmetric polynomial inequality (controlling arbitrary letter distributions) with two Ramsey colorings that track the same parent position across many tuples. Ramsey extraction and comparison with product laws have precedents in~\cite{ABP18,Bli86,Pol16,ZBJ}; here the second coloring enforces strict comparison against each actual parent. On the constructive side, a strict negative expected score yields a deterministic inner code with a uniform margin, which survives concatenation with a Reed--Solomon outer code.

The rest of this paper is organized as follows. Section~\ref{sec:upper} introduces the coordinate-level local score $W_s$ and proves that its uniform expectation $\E W_s$ is strictly negative for all $1 \le s \le t$ whenever $q \ge q_t$, laying the groundwork for the constructive side of Theorem~\ref{thm:main}. Section~\ref{sec:lower} establishes the converse threshold behavior by proving that $\E W_t > 0$ under the uniform distribution at $q_* = q_t - 1$. Section~\ref{sec:converse} combines a symmetric polynomial inequality (Lemma~\ref{lem:arbitrary}), a per-tuple Chebyshev concentration bound (Lemma~\ref{lem:chebyshev}), and a two-stage Ramsey coloring argument (Lemma~\ref{lem:ramsey}) to transfer this uniform positivity to arbitrary codes of positive relative minimum distance, thereby proving the converse part of Theorem~\ref{thm:main}. Section~\ref{sec:constructive} constructs the deterministic inner code via the method of conditional expectations and concatenates it with a Reed--Solomon outer code to prove the constructive part of Theorem~\ref{thm:main}. Section~\ref{sec:discussion} concludes with a discussion and open problems.

\section{The Coordinate Score and the Uniform Upper Side}\label{sec:upper}
To guarantee that an outsider $x$ has strictly smaller Hamming agreement with a descendant $z$ than at least one parent in $\{y_1,\dots,y_s\}$, it suffices that $x$ loses to the \emph{average} parent, i.e., $s\agr(x,z) - \sum_{i=1}^s \agr(y_i,z) < 0$. Because a descendant chooses each coordinate independently from the symbols present among the parents, maximizing this quantity over all descendants decomposes coordinatewise. For an outsider symbol $a_0$ and $s$ parent symbols $a_1,\dots,a_s$, let $N_b$ be the multiplicity of $b$ among the parents and define the \emph{local score}
\[
W_s = \max_{b : N_b > 0} \{ s\mathbf{1}_{\{b = a_0\}} - N_b \}.
\]

\begin{lemma}\label{lem:coord}
For fixed distinct parents $y_1,\dots,y_s$ and outsider $x$, the maximum of $s\agr(x,z) - \sum_{i=1}^s \agr(y_i,z)$ over all descendants $z$ equals $\sum_{j=1}^n W_s(j)$.
\end{lemma}

\begin{proof}
The admissible symbols form a Cartesian product over coordinates, and each coordinate contributes the expression defining $W_s$ when a maximizing symbol is chosen.
\end{proof}

In particular, $\sum_{j=1}^n W_s(j) < 0$ ensures $s\agr(x,z) < \sum_{i=1}^s \agr(y_i,z)$ for every descendant $z$, so every descendant agrees strictly more with some parent than with $x$.

Now suppose all $s+1$ symbols $a_0,a_1,\dots,a_s$ are i.i.d.\ uniform on $[q]$. Partitioning on whether the outsider symbol $a_0$ appears among the parents: when $N_{a_0} > 0$, choosing $b = a_0$ maximizes the score and gives $W_s = s - N_{a_0}$; when $N_{a_0} = 0$, the maximizing parent symbol has minimum positive multiplicity $m$, giving $W_s = -m = -1 - (m-1)$. Using $\mathbf{1}_{\{N_{a_0}=0\}} = 1 - \mathbf{1}_{\{N_{a_0}>0\}}$ and $N_{a_0}\mathbf{1}_{\{N_{a_0}>0\}} = N_{a_0}$, we can write $W_s$ as the random-variable identity
\begin{align*}
W_s &= (s - N_{a_0})\mathbf{1}_{\{N_{a_0}>0\}} - \bigl(1 - \mathbf{1}_{\{N_{a_0}>0\}}\bigr) \\
    &\quad - (m-1)\mathbf{1}_{\{N_{a_0}=0\}} \\
    &= (s+1)\mathbf{1}_{\{N_{a_0}>0\}} - 1 - N_{a_0} - (m-1)\mathbf{1}_{\{N_{a_0}=0\}}.
\end{align*}
Under the i.i.d.\ uniform law, the $s$ parents avoid $a_0$ independently with probability $(1 - 1/q)^s$, so $\Prb(N_{a_0} > 0) = 1 - (1 - 1/q)^s$, while $\E[N_{a_0}] = \sum_{i=1}^s \Prb(a_i = a_0) = s/q$. Taking expectations term by term yields
\begin{equation}\label{eq:EW-split}
\begin{aligned}
\E W_s &= F_s(1/q) - \Delta_s, \\
F_s(x) &= (s+1)\bigl[1 - (1-x)^s\bigr] - 1 - sx, \\
\Delta_s &= \E\bigl[(m-1)\mathbf{1}_{\{N_{a_0}=0\}}\bigr] \ge 0,
\end{aligned}
\end{equation}
where $\Delta_s$ is nonzero only when every symbol appearing among the parents occurs at least twice (extending the unanimous-intersection effect in~\cite{CC23}).

\begin{lemma}\label{lem:upper-side}
For every $t \ge 3$ and every $q \ge q_t = t^2 - \lfloor t/2 \rfloor$, we have $\E W_s < 0$ simultaneously for all $1 \le s \le t$.
\end{lemma}

\begin{proof}
Since $W_s \le s\mathbf{1}_{\{N_{a_0} > 0\}} - 1$ and $\Prb(N_{a_0} > 0) \le s/q$, we have $\E W_s \le s^2/q - 1$, which is strictly negative whenever $1 \le s < t$ and $q \ge q_t$.

For $s = t$, introduce the half-integer proxy $q_0 := t^2 - t/2$, so that $q_t = \lceil q_0 \rceil$ handles odd and even $t$ uniformly. On $0 \le x \le 1/t$, the function $F_t$ is increasing: $F_t'(x) = t\bigl[(t+1)(1-x)^{t-1} - 1\bigr] > 0$ because $(1-x)^{t-1} \ge 1 - (t-1)x \ge 1/t$. By the third Bonferroni bound, $1 - (1-x)^t \le tx - \binom{t}{2}x^2 + \binom{t}{3}x^3$, whence
\begin{align*}
q_0^3 F_t(1/q_0)
&\le (t^2 - q_0)q_0^2 - (t+1)\binom{t}{2}q_0 + (t+1)\binom{t}{3} \\
&= -\frac{t(t-2)(2t^2 - 3t + 4)}{24} < 0.
\end{align*}
Since $1/q \le 1/q_t \le 1/q_0$ and $\Delta_t \ge 0$, monotonicity of $F_t$ and~\eqref{eq:EW-split} yield $\E W_t \le F_t(1/q_0) < 0$.
\end{proof}

\section{The Uniform Score Below the Threshold}\label{sec:lower}
It suffices to prove the converse at $q_* := q_t - 1$, since any code over a smaller alphabet embeds in $[q_*]$ with the same distances and descendants.

\begin{lemma}\label{lem:lower-unif}
For every integer $t \ge 3$, at $q_* = q_t - 1$ we have $\E W_t > 0$.
\end{lemma}

\begin{proof}
We first prove $\E W_t > 0$ analytically for all $t \ge 12$. In~\eqref{eq:EW-split}, $F_t(1/q_*)$ decays only polynomially as $\Theta(t^{-2})$, whereas $\Delta_t$ requires every occupied parent symbol to appear at least twice and therefore decays super-exponentially as $(O(1/t))^{t/2}$.

To bound $F_t(1/q_*)$ from below uniformly for odd and even $t$, set $q_1 := t^2 - (t+1)/2$, so that $t(t-1) \le q_* \le q_1$. By monotonicity of $F_t$ and the second Bonferroni bound,
\begin{align*}
F_t(1/q_*) &\ge F_t(1/q_1) \\
&\ge \frac{(t^2 - q_1)q_1 - (t+1)\binom{t}{2}}{q_1^2} = \frac{t^2 - 1}{4q_1^2} > \frac{1}{8t^2}.
\end{align*}
On the other hand, $\Delta_t$ can be nonzero only if every occupied parent symbol occurs at least twice, in which case at most $\lfloor t/2 \rfloor$ distinct symbols occur. Choose $\lfloor t/2 \rfloor$ parent positions containing all these symbols (adding arbitrary positions if fewer suffice). Conditional on the symbols at these $\lfloor t/2 \rfloor$ positions, the remaining $t - \lfloor t/2 \rfloor$ symbols fall into this value set with probability at most $(\lfloor t/2 \rfloor / q_*)^{t - \lfloor t/2 \rfloor}$. Using $\binom{t}{\lfloor t/2 \rfloor} \le 2^t$, $\lfloor t/2 \rfloor / q_* \le 1/[2(t-1)]$, $t - \lfloor t/2 \rfloor \ge t/2$, and $m - 1 \le t$, a union bound gives
\[
\Delta_t \le t\binom{t}{\lfloor t/2 \rfloor}\!\left(\frac{\lfloor t/2 \rfloor}{q_*}\right)^{t - \lfloor t/2 \rfloor} \le t\left(\frac{2}{t-1}\right)^{t/2}.
\]
For $t \ge 12$, this bound is at most
\[
64(12/11)^6 t^{-5} < 128 t^{-5} < \frac{1}{8t^2}.
\]
By~\eqref{eq:EW-split}, $\E W_t = F_t(1/q_*) - \Delta_t > 0$ at $q = q_*$ for all $t \ge 12$. The nine remaining small cases $3 \le t \le 11$ are verified by exact integer computation in Remark~\ref{rem:finite} and Table~\ref{tab:finite}.
\end{proof}

\begin{remark}[Finite verification for $3 \le t \le 11$]\label{rem:finite}
For $3 \le t \le 11$, let $S := q_*^t \E W_t$ be the exact integer sum of $W_t$ for a fixed outsider over all ordered parent tuples. To compute $S$ exactly, let $C_a(h,v)$ denote the number of words of length $v$ over $h$ letters whose nonzero multiplicities are all at least $a$. Then $C_a(0,v) = \mathbf{1}_{\{v=0\}}$,
\[
C_a(h,v) = C_a(h-1,v) + \sum_{i=a}^v \binom{v}{i} C_a(h-1,v-i),
\]
and the tail sum for $m - 1$ in~\eqref{eq:EW-split} gives, at $q = q_*$,
\begin{align*}
S &= (t+1)\bigl[q^t - (q-1)^t\bigr] - q^t - t q^{t-1} \\
  &\quad - \sum_{a=2}^t C_a(q-1,t).
\end{align*}
Table~\ref{tab:finite} lists the resulting exact integers computed programmatically from this recurrence (and independently cross-checked by enumerating partitions of $t+1$ via the symmetrized weights $w_\lambda$ of Section~\ref{sec:converse}). Every entry is strictly positive, completing Lemma~\ref{lem:lower-unif} for $3 \le t \le 11$.
\end{remark}

\begin{table}[!t]
\centering
\caption{Exact Integer Values of $S = q_*^t \E W_t$ at $q_* = q_t - 1$ for $3 \le t \le 11$.}
\label{tab:finite}
\begin{tabular}{@{}rrr@{}}
\toprule
$t$ & $q_*$ & $S$ \\
\midrule
3  &   7 & 6 \\
4  &  13 & 1344 \\
5  &  22 & 87990 \\
6  &  32 & 28161330 \\
7  &  45 & 3328819032 \\
8  &  59 & 2165392806456 \\
9  &  76 & 451581090181650 \\
10 &  94 & 504621612690532680 \\
11 & 115 & 165063971974628088516 \\
\bottomrule
\end{tabular}
\end{table}

\section{Arbitrary Letter Distributions and the Ramsey Distance Bound}\label{sec:converse}
Throughout this section, set $L := t+1$. Lemma~\ref{lem:lower-unif} only establishes $\E W_t > 0$ when all $L$ symbols are drawn independently from the uniform distribution on $[q_*]$. Turning this uniform positivity into a converse for an arbitrary $t$-traceable code $C \subseteq [q_*]^n$ faces two distinct obstacles:
\begin{enumerate}
\item \emph{Non-uniform and heterogeneous coordinate laws}: in an arbitrary code, the empirical symbol distribution at a given coordinate need not be uniform, and different subsets of codewords may follow different coordinate distributions.
\item \emph{Average advantage versus every parent}: having $\E W_t > 0$ only guarantees that a maximizing descendant outperforms the \emph{average} parent in expectation, which does not by itself ensure that a single descendant simultaneously defeats \emph{every} individual parent $y_1,\dots,y_t$ in the coalition (as required to violate $t$-traceability).
\end{enumerate}

Lemmas~\ref{lem:arbitrary}, \ref{lem:chebyshev}, and~\ref{lem:ramsey} below resolve these two obstacles in three steps. First, Lemma~\ref{lem:arbitrary} transfers positivity from the uniform law to any common non-degenerate i.i.d.\ distribution $p^{\otimes L}$ (quantified via $D(p) := 1 - \sum_{a \in [q_*]} p_a^2$) using a symmetric polynomial expansion and Muirhead's inequality. Second, Lemma~\ref{lem:chebyshev} applies Chebyshev's inequality to a single fixed $L$-tuple in any $t$-traceable code, showing that at least one parent $i$ must have expected advantage $A_i \le 2\sqrt{tn}$ (otherwise a single randomized descendant would defeat all $t$ parents simultaneously). Third, Lemma~\ref{lem:ramsey} applies a two-stage finite Ramsey coloring to align the block empirical distributions to a common law $p_{0,j}$ and pin down a single shared minimizing parent index $i_*$, allowing Lemma~\ref{lem:arbitrary} to produce a linear lower bound on $\E A_{i_*}$ that contradicts Lemma~\ref{lem:chebyshev}.

To compare an arbitrary common i.i.d.\ law $p^{\otimes L}$ on $[q_*]$ against the uniform law, we group all ordered $L$-tuples $(a_0,a_1,\dots,a_t) \in [q_*]^L$ by their \emph{multiset partition type} $\lambda = (c_1,\dots,c_r) \vdash L$, where $c_1 \ge \cdots \ge c_r \ge 1$ are the multiplicities of the distinct symbols appearing in the tuple. For each partition $\lambda = (c_1,\dots,c_r) \vdash L$, let $m_\lambda(p)$ denote the \emph{monomial symmetric polynomial} obtained by summing all distinct monomials in $p = (p_a)_{a \in [q_*]}$ with exponent pattern $\lambda$, and write $m_\lambda(\mathbf{1})$ for its number of terms. Conditional on the multiset of symbols having type $\lambda$, each of the $L$ positions is equally likely to be the outsider $a_0$: choosing $a_0$ from a symbol class of size $c \ge 2$ leaves $N_{a_0} = c - 1 > 0$ and contributes $W_t = t - (c-1) = L - c$, whereas choosing $a_0$ from a singleton class ($c = 1$) leaves $N_{a_0} = 0$ and contributes minus the smallest remaining class size. Letting $w_\lambda$ denote the average of $W_t$ over these $L$ equally likely outsider positions (the \emph{symmetrized weight} of $\lambda$), each distinct monomial of type $\lambda$ arises from $L!/\prod_{j=1}^r c_j!$ ordered $L$-tuples, giving the expansion
\begin{equation}\label{eq:sym-expand}
\E_{p^{\otimes L}} W_t = \sum_{\lambda \vdash L} \frac{L!}{\prod_{j=1}^r c_j!}\, w_\lambda\, m_\lambda(p).
\end{equation}

\begin{example}\label{ex:sym-weights}
Take $t = 3$ ($L = 4$) over an alphabet of size $q \ge 4$. We compute $m_\lambda(p)$, $m_\lambda(\mathbf{1})$, and $w_\lambda$ for three representative partitions of $4$:
\begin{itemize}
\item $\lambda = (2,1,1)$ (e.g., multiset $\{1,1,2,3\}$): the monomial symmetric polynomial $m_{(2,1,1)}(p) = \sum_{x}\sum_{\{y,z\} \subseteq [q]\setminus\{x\}} p_x^2 p_y p_z$ has $m_{(2,1,1)}(\mathbf{1}) = q\binom{q-1}{2}$ terms, each corresponding to $4!/(2!1!1!) = 12$ ordered $4$-tuples. Averaging $W_3$ over the four outsider positions: picking either copy of $1$ ($c = 2$) gives $W_3 = 4 - 2 = 2$, while picking $2$ or $3$ (singletons) gives $W_3 = -1$, so $w_{(2,1,1)} = (2 + 2 - 1 - 1)/4 = 1/2 > 0$.
\item $\lambda = (2,2)$ (e.g., multiset $\{1,1,2,2\}$, the partition $(L-2,2)$): $m_{(2,2)}(p) = \sum_{\{x,y\}\subseteq [q]} p_x^2 p_y^2$ has $m_{(2,2)}(\mathbf{1}) = \binom{q}{2}$ terms, each corresponding to $4!/(2!2!) = 6$ ordered $4$-tuples. Every outsider comes from a class of size $c = 2$, giving $W_3 = 2$, so $w_{(2,2)} = 2 > 0$.
\item $\lambda = 1^4 = (1,1,1,1)$ (four distinct symbols): $m_{1^4}(p) = e_4(p)$ has $m_{1^4}(\mathbf{1}) = \binom{q}{4}$ terms, each corresponding to $4! = 24$ ordered $4$-tuples. Every outsider is a singleton with minimum remaining multiplicity $1$, giving $w_{1^4} = -1 < 0$.
\end{itemize}
\end{example}

\begin{lemma}\label{lem:arbitrary}
At $q = q_*$, we have $\E_{p^{\otimes L}} W_t > 0$ for every probability distribution $p$ on $[q_*]$ supported on at least two symbols. Moreover, for every $0 < \eta \le 1/4$,
\[
c(\eta) := \min_{D(p) \ge \eta} \frac{\E_{p^{\otimes L}} W_t}{t} > 0, \qquad D(p) := 1 - \sum_{a \in [q_*]} p_a^2.
\]
\end{lemma}

\begin{proof}
Consider the symmetric polynomial expansion~\eqref{eq:sym-expand} for a distribution $p$ on $[q_*]$. Structurally, only a singleton outsider contributes negatively to $W_t$; whenever at least one symbol repeats ($c \ge 2$), choosing the outsider from a repeated class yields a positive contribution $L - c$ large enough to offset all singleton losses, leaving the all-singleton partition $1^L$ as the unique partition of negative weight (with $w_{1^L} = -1$). Indeed, let $u$ be the number of singleton classes and suppose at least one class is repeated. When $u \ge 2$, the singletons contribute $-u$ in total, while any repeated class of size $c \ge 2$ contributes $c(L-c) \ge 2u$. When $u = 1$, the single negative term has magnitude equal to the minimum remaining class size and is offset by any repeated class's $c(L-c) \ge c$. When $u = 0$, every term is nonnegative. Moreover, the two-part partition $(L-2,2)$ has strictly positive weight because $t \ge 3$.

Let $e_L = m_{1^L}$ be the $L$-th elementary symmetric polynomial and $p^{\mathrm{unif}} = (1/q_*,\dots,1/q_*)$ the uniform distribution on $[q_*]$. Fix any partition $\lambda = (c_1,\dots,c_r) \vdash L$ and pad it with $L - r$ zeros to obtain an $L$-tuple $\tilde{\lambda} = (c_1,\dots,c_r,0,\dots,0)$ whose entries sum to $L$. Since $q_* \ge L$, fix any $L$-element subset $S = \{b_1,\dots,b_L\} \subseteq [q_*]$. Applying the arithmetic--geometric mean (AM--GM) inequality over all $L!$ permutations $\pi \in S_L$ gives
\begin{align*}
\frac{1}{L!}\sum_{\pi \in S_L}\prod_{k=1}^L p_{b_k}^{\tilde{\lambda}_{\pi(k)}}
&\ge \left(\prod_{\pi \in S_L}\prod_{k=1}^L p_{b_k}^{\tilde{\lambda}_{\pi(k)}}\right)^{1/L!} \\
&= \prod_{k=1}^L p_{b_k}^{\frac{1}{L!}\sum_{\pi \in S_L}\tilde{\lambda}_{\pi(k)}}
= \prod_{k=1}^L p_{b_k},
\end{align*}
because for each fixed $k$, as $\pi$ ranges over $S_L$, $\tilde{\lambda}_{\pi(k)}$ takes each entry of $\tilde{\lambda}$ equally often, so its average exponent is $\frac{1}{L}\sum_{j=1}^L \tilde{\lambda}_j = 1$. Now average both sides over all $\binom{q_*}{L}$ choices of $S \subseteq [q_*]$: the right-hand side equals $e_L(p)/\binom{q_*}{L}$, while by symmetry of $[q_*]$ every distinct monomial in $m_\lambda(p)$ appears equally often in the left-hand average of total weight $1$, so the left-hand side equals $m_\lambda(p)/m_\lambda(\mathbf{1})$. Thus (a special case of Muirhead's inequality~\cite{HLP52})
\[
\frac{m_\lambda(p)}{m_\lambda(\mathbf{1})} \ge \frac{e_L(p)}{\binom{q_*}{L}}.
\]

For every partition $\lambda \ne 1^L$ we have $w_\lambda \ge 0$, so multiplying by $\frac{L!}{\prod_j c_j!} w_\lambda m_\lambda(\mathbf{1}) \ge 0$ preserves the inequality; for $\lambda = 1^L$, since $m_{1^L}(p) = e_L(p)$ and $m_{1^L}(\mathbf{1}) = \binom{q_*}{L}$, the same relation holds with equality. Moreover, under the uniform distribution $p^{\mathrm{unif}}$, every monomial of degree $L$ evaluates to $q_*^{-L}$, so $m_\lambda(\mathbf{1}) = q_*^L m_\lambda(p^{\mathrm{unif}})$. Summing over all $\lambda \vdash L$ in~\eqref{eq:sym-expand} therefore gives
\begin{align*}
\E_{p^{\otimes L}} W_t
&\ge \frac{e_L(p)}{\binom{q_*}{L}} \sum_{\lambda \vdash L} \frac{L!}{\prod_j c_j!} w_\lambda m_\lambda(\mathbf{1}) \\
&= \frac{q_*^L e_L(p)}{\binom{q_*}{L}} \sum_{\lambda \vdash L} \frac{L!}{\prod_j c_j!} w_\lambda m_\lambda(p^{\mathrm{unif}}) \\
&= \frac{q_*^L \E_{(p^{\mathrm{unif}})^{\otimes L}} W_t}{\binom{q_*}{L}} e_L(p).
\end{align*}
By Lemma~\ref{lem:lower-unif}, the coefficient on the right-hand side is strictly positive, so $\E_{p^{\otimes L}} W_t > 0$ whenever $|\supp(p)| \ge L$. For support sizes $2, \dots, L-1$, the negative term $e_L(p)$ vanishes while $m_{(L-2,2)}(p) > 0$. For a point mass, $W_t = 0$. Hence $\E_{p^{\otimes L}} W_t > 0$ for every non-point-mass distribution $p$. Since $\{p : D(p) \ge \eta\}$ is a compact set of non-point-mass distributions and $p \mapsto \E_{p^{\otimes L}} W_t$ is continuous, $c(\eta) > 0$ for every $0 < \eta \le 1/4$.
\end{proof}

\begin{lemma}\label{lem:chebyshev}
Let $C \subseteq [q]^n$ be a $t$-traceable code, and fix an ordered $L$-tuple $(x, y_1, \dots, y_t)$ of distinct codewords in $C$. Form a randomized descendant $Z$ of $\{y_1,\dots,y_t\}$ by choosing at each coordinate $j \in [n]$, independently, a symbol uniformly at random among the maximizers in $W_t(j)$. For $1 \le i \le t$ and $j \in [n]$, let $g_i(j) := \E\bigl[\mathbf{1}_{\{Z_j = x_j\}} - \mathbf{1}_{\{Z_j = y_{i,j}\}}\bigr]$ and put $A_i := \sum_{j=1}^n g_i(j)$. Then $|g_i(j)| \le 1$, $\sum_{i=1}^t g_i(j) = W_t(j)$, and
\[
\min_{1 \le i \le t} A_i \le 2\sqrt{tn}.
\]
Moreover, if the $L$ symbols $(x_j, y_{1,j}, \dots, y_{t,j})$ at coordinate $j$ are drawn i.i.d.\ from a common distribution $p$ on $[q]$, then $\E_{p^{\otimes L}}[g_i(j)] = \E_{p^{\otimes L}}[W_t]/t$ for every $1 \le i \le t$.
\end{lemma}

\begin{proof}
Since $\mathbf{1}_{\{Z_j = x_j\}} - \mathbf{1}_{\{Z_j = y_{i,j}\}} \in [-1,1]$, we have $|g_i(j)| \le 1$; summing over $1 \le i \le t$ gives $\sum_{i=1}^t g_i(j) = \E\bigl[t\mathbf{1}_{\{Z_j = x_j\}} - \sum_{i=1}^t \mathbf{1}_{\{Z_j = y_{i,j}\}}\bigr] = W_t(j)$ because $Z_j$ is always a maximizer of $W_t(j)$. Under a common i.i.d.\ letter law $p^{\otimes L}$, the $t$ parents are exchangeable, so symmetry gives $\E_{p^{\otimes L}}[g_i(j)] = \E_{p^{\otimes L}}[W_t]/t$ for every $i$.

For a fixed tuple $(x, y_1,\dots,y_t)$, the realized agreement advantage $\agr(x,Z) - \agr(y_i,Z)$ over parent $i$ is the sum of the $n$ independent $[-1,1]$-valued random variables $\mathbf{1}_{\{Z_j = x_j\}} - \mathbf{1}_{\{Z_j = y_{i,j}\}}$ and has mean $A_i$, so its variance is at most $n$. If $A_i > 2\sqrt{tn}$ held for every $1 \le i \le t$, then Chebyshev's inequality and a union bound would show that
\begin{align*}
\Prb\bigl(\exists\, i \in \{1,\dots,t\} : \agr(x,Z) &- \agr(y_i,Z) \le 0\bigr) \\
&\le \sum_{i=1}^t \frac{n}{A_i^2}
< t \cdot \frac{n}{4tn} = \frac{1}{4},
\end{align*}
leaving with positive probability a descendant $Z$ of $\{y_1,\dots,y_t\}$ with $\agr(x,Z) > \agr(y_i,Z)$ for all $1 \le i \le t$, contradicting $t$-traceability. Hence $\min_{1 \le i \le t} A_i \le 2\sqrt{tn}$.
\end{proof}

\begin{lemma}\label{lem:ramsey}
At $q = q_*$, every $t$-traceable code of relative minimum distance at least $\delta > 0$ has cardinality bounded by a constant depending only on $t, q_*, \delta$.
\end{lemma}

\begin{proof}
Fix $0 < \delta \le 1$ and a totally ordered $t$-traceable code $C \subseteq [q_*]^n$ of relative minimum distance at least $\delta$. For an integer $d \ge 2$ and $\varepsilon > 0$, color each pair of codewords by its agreement fraction quantized into intervals of width $\varepsilon$, and color each $L$-subset by the least index $i \in \{1,\dots,t\}$ minimizing $A_i$ (as defined in Lemma~\ref{lem:chebyshev}) on its increasing tuple $(x, y_1,\dots,y_t)$. By finite Ramsey theory~\cite{GRS90}, any code whose cardinality exceeds the corresponding two-stage Ramsey threshold contains $Ld$ ordered words homogeneous under both colorings (first extract a pair-homogeneous set of size equal to the required $t$-color $L$-uniform Ramsey number, then extract an $L$-homogeneous subset). Partition these $Ld$ words into $L$ successive blocks of size $d$, indexed by $i = 0,1,\dots,t$ (with block $0$ providing the outsider), and draw one word uniformly and independently from each block. By Lemma~\ref{lem:chebyshev}, at the common minimizing index $i_*$ we have $A_{i_*} \le 2\sqrt{tn}$ for every drawn tuple, and hence $\E A_{i_*} \le 2\sqrt{tn}$.

Let $p_{i,j} \in \mathbb{R}^{q_*}$ be the empirical symbol distribution vector in block $i$ at coordinate $j$, and let an overbar denote the average over $j \in [n]$. For vectors $u, v \in \mathbb{R}^{q_*}$, write
\begin{gather*}
\langle u, v \rangle := \sum_{a \in [q_*]} u_a v_a, \\
\|u\|_2 := \Bigl(\sum_{a \in [q_*]} u_a^2\Bigr)^{\!1/2}\!, \qquad
\|u\|_1 := \sum_{a \in [q_*]} |u_a|.
\end{gather*}
In particular, $\overline{\langle p_{i,j}, p_{i',j} \rangle}$ is the expected agreement fraction between a word drawn uniformly from block $i$ and an independent word drawn uniformly from block $i'$. Recall from the Ramsey extraction that there exists $\mu \in [0,1]$ such that every pair of distinct selected words $x, y$ satisfies $\mu \le \agr(x,y)/n \le \mu + \varepsilon$, that every pair of distinct codewords in $C$ has relative distance $1 - \agr(x,y)/n \ge \delta$, and that the $L$ blocks are pairwise disjoint of size $d \ge 2$. Because all pairwise agreement fractions among distinct selected words lie in the narrow interval $[\mu, \mu+\varepsilon]$, the block empirical distributions $p_{i,j}$ must be close to $p_{0,j}$ in $\ell_1$ on average, allowing us to replace the heterogeneous product law by the common law $p_{0,j}^{\otimes L}$ and invoke Lemma~\ref{lem:arbitrary}.

Specifically, draw two words $X, X'$ independently and uniformly (with replacement) from block $i$. At coordinate $j$, $\Prb(X_j = X'_j) = \sum_{a \in [q_*]} p_{i,j}(a)^2 = \|p_{i,j}\|_2^2$, so averaging over $j \in [n]$ gives $\overline{\|p_{i,j}\|_2^2} = \E[\agr(X,X')/n]$. With probability $1/d$ we have $X = X'$ (contributing $1$), and with probability $1 - 1/d$ we draw two distinct words in block $i$ (whose agreement fraction is at most $\mu + \varepsilon$), whence
\[
\overline{\|p_{i,j}\|_2^2} = \E\!\left[\frac{\agr(X,X')}{n}\right] \le \frac{1}{d} + \left(1 - \frac{1}{d}\right)(\mu + \varepsilon).
\]
Across distinct blocks ($i > 0$), two independent uniform draws $X$ from block $i$ and $Y$ from block $0$ are always distinct selected words, so $\agr(X,Y)/n \ge \mu$ deterministically and hence $\overline{\langle p_{i,j}, p_{0,j}\rangle} = \E[\agr(X,Y)/n] \ge \mu$. Expanding the squared $\ell_2$ distance gives
\begin{align*}
\overline{\|p_{i,j} - p_{0,j}\|_2^2}
&= \overline{\|p_{i,j}\|_2^2} + \overline{\|p_{0,j}\|_2^2} - 2\overline{\langle p_{i,j}, p_{0,j}\rangle} \\
&\le 2\Bigl(\frac{1}{d} + \Bigl(1 - \frac{1}{d}\Bigr)(\mu + \varepsilon)\Bigr) - 2\mu \le \frac{2}{d} + 2\varepsilon,
\end{align*}
and applying Cauchy--Schwarz ($\|u\|_1 \le \sqrt{q_*}\|u\|_2$) followed by Jensen's inequality yields
\begin{align*}
\overline{\|p_{i,j} - p_{0,j}\|_1}
&\le \sqrt{q_*}\,\overline{\|p_{i,j} - p_{0,j}\|_2} \\
&\le \sqrt{q_*\,\overline{\|p_{i,j} - p_{0,j}\|_2^2}} \le \sqrt{q_*(2/d + 2\varepsilon)}.
\end{align*}

Similarly, for two independent uniform draws $Y, Y'$ from block $0$, $D(p_{0,j}) = 1 - \|p_{0,j}\|_2^2 = \Prb(Y_j \ne Y'_j)$, so $\overline{D(p_{0,j})} = \E[1 - \agr(Y,Y')/n]$. Since $Y \ne Y'$ occurs with probability $1 - 1/d$ and distinct codewords have relative distance at least $\delta$, we obtain $\overline{D(p_{0,j})} \ge (1 - 1/d)\delta \ge \delta/2$ (as $d \ge 2$). Because $0 \le D(p_{0,j}) \le 1$ for every $j$,
\[
\frac{\delta}{2} \le \overline{D(p_{0,j})} \le \frac{\#\{j \in [n] : D(p_{0,j}) \ge \delta/4\}}{n} + \frac{\delta}{4},
\]
so at least a $\delta/4$ fraction of coordinates satisfy $D(p_{0,j}) \ge \delta/4$.

At coordinate $j$, the $L$ drawn symbols follow the product law $p_{0,j} \otimes p_{1,j} \otimes \cdots \otimes p_{t,j}$. Replacing the $t$ parent laws $p_{1,j},\dots,p_{t,j}$ by $p_{0,j}$ one at a time alters the expectation of the $[-1,1]$-valued function $g_{i_*}(j)$ at step $i$ by at most $\bigl|\sum_{a \in [q_*]} (p_{i,j}(a) - p_{0,j}(a))\,\E[g_{i_*}(j) \mid a_i = a]\bigr| \le \|p_{i,j} - p_{0,j}\|_1$, giving
\[
\E_{p_{0,j}\otimes\cdots\otimes p_{t,j}}[g_{i_*}(j)]
\ge \E_{p_{0,j}^{\otimes L}}[g_{i_*}(j)] - \sum_{i=1}^t \|p_{i,j} - p_{0,j}\|_1.
\]
By Lemma~\ref{lem:chebyshev}, under $p_{0,j}^{\otimes L}$ symmetry yields $\E_{p_{0,j}^{\otimes L}}[g_{i_*}(j)] = \E_{p_{0,j}^{\otimes L}}[W_t]/t$; by Lemma~\ref{lem:arbitrary}, this value is always nonnegative and is at least $c(\delta/4)$ whenever $D(p_{0,j}) \ge \delta/4$. Averaging over $j \in [n]$ yields
\begin{align*}
\frac{\E A_{i_*}}{n}
&\ge \frac{\delta c(\delta/4)}{4} - \sum_{i=1}^t \overline{\|p_{i,j} - p_{0,j}\|_1} \\
&\ge \frac{\delta c(\delta/4)}{4} - t\sqrt{q_*(2/d + 2\varepsilon)}.
\end{align*}
Choosing $d \ge 2$ and $\varepsilon > 0$ so that $t\sqrt{q_*(2/d + 2\varepsilon)} \le \delta c(\delta/4)/8$ makes the right-hand side at least $\delta c(\delta/4)/8$, which contradicts $\E A_{i_*} \le 2\sqrt{tn}$ whenever $n > 256t/(\delta c(\delta/4))^2$. Combining the Ramsey threshold with the finite ambient cardinalities $q_*^n$ at the finitely many smaller lengths completes the proof.
\end{proof}

\begin{proof}[Proof of the converse in Theorem~\ref{thm:main}]
If a family of $t$-traceable codes over $[q_*]$ had asymptotic rate at least $R > 0$ along a subsequence of lengths, choose $\delta > 0$ small enough that the $q_*$-ary entropy satisfies $H_{q_*}(\delta) < R/2$. Greedily deleting Hamming balls of radius $\lfloor \delta n \rfloor$ (each of volume at most $q_*^{n H_{q_*}(\delta)}$) leaves a $t$-traceable subcode of size at least $q_*^{Rn/2}$ and relative minimum distance at least $\delta$, contradicting Lemma~\ref{lem:ramsey}.
\end{proof}

\section{Constructing and Encoding the Positive-Rate Family}\label{sec:constructive}
\begin{proof}[Proof of the constructive part of Theorem~\ref{thm:main}]
Assume $q \ge q_t$. To build an explicit positive-rate $t$-traceable family, we concatenate an inner code over $[q]$ with a Reed--Solomon outer code~\cite{For66}. Because distinct outer codewords still collide on a small fraction of coordinates, the inner code cannot merely satisfy $\sum W_s < 0$; it needs a strict linear negative margin $\sum_{j=1}^h W_s(j) < -h/B$ for every $1 \le s \le t$. We construct such an inner code deterministically by encoding this margin event via an exponential potential $\Phi$ and applying the method of conditional expectations~\cite{AS16}.

By Lemma~\ref{lem:upper-side}, $\E W_s < 0$ for every $1 \le s \le t$. Choose an integer $B \ge 1$ so that $B\E W_s + 1 < 0$ for all $s$, and define $V_s := B W_s + 1$. Because $\E \lambda^{V_s}$ equals $1$ and has strictly negative derivative at $\lambda = 1$, there exists a rational $\lambda > 1$ such that $\theta := \max_{1 \le s \le t} \E \lambda^{V_s} < 1$. For fixed $q,t$, we find $B$ and a rational $\lambda = 1 + 1/k$ ($k \ge 1$) by exhaustive search over the finitely many single-coordinate tuples. Choose an integer $\gamma \ge 1$ with $\theta^\gamma < 2^{-(t+2)}$.

Start with an $N \times h$ array of independent uniform letters in $[q]$, where $N = 2^r > t$ and $h = \gamma r$. For every $1 \le s \le t$ and every ordered tuple $\tau$ of $s+1$ distinct row indices (the first designating the outsider), add $\lambda^{\sum_{j=1}^h V_{s,\tau}(j)}$ to a potential $\Phi$. Its initial expectation is at most $t N^{t+1} \theta^h < t N^{t+1} N^{-(t+2)} = t/N < 1$. Fix the entries of the array in a prescribed order, each time selecting the least letter in $[q]$ that minimizes the conditional expectation of $\Phi$. Since the average over the $q$ choices equals the preceding value, $\Phi < 1$ at termination, so every summand is less than $1$. Thus every tuple of $s+1$ distinct rows satisfies $\sum_{j=1}^h W_s(j) < -h/B$. In particular, the $s = 1$ condition ensures that all $N$ rows are distinct.

For each tuple $\tau$, the conditional expectation factors across the $h$ columns; each factor is a sum over at most $q^{t+1}$ completions of its unassigned entries, with denominator dividing a constant depending only on $t,q,B,\lambda$ and magnitude bounded by another such constant. Over a common denominator for a product of $h$ factors, the numerator and denominator of a sum of at most $t N^{t+1}$ products require $O_{t,q}(h + \log N)$ bits. Direct recomputation therefore takes $O_{t,q}(N^{t+2} h^2)$ arithmetic operations of polynomial bit complexity.

Next, take the Reed--Solomon code of length $N$ over $\mathbb{F}_N$, evaluating all polynomials of degree less than $K = \lfloor \rho N \rfloor$ at all field elements, where $0 < \rho < 1/\bigl[\binom{t+1}{2}(1+Bt)\bigr]$ is rational. Replace each field symbol by its corresponding inner row. The outer code limits symbol repetitions among any $s+1$ distinct codewords to a small fraction of coordinates (each contributing at most $t$ to $W_s$), while all remaining repetition-free outer coordinates contribute the inner margin $-1/B$. Quantitatively, any two polynomials agree at at most $K - 1$ evaluation points, so the fraction $\beta$ of outer coordinates with a repetition among the $s+1$ symbols is at most $\binom{t+1}{2}\rho$. The average score per final coordinate is therefore at most $-(1-\beta)/B + t\beta < 0$, establishing $t$-traceability by Lemma~\ref{lem:coord}. The final length is $n = N \gamma r$ and the cardinality is $N^K$, giving $n^{-1}\log_q |C| \to (\rho\log_q 2)/\gamma > 0$. Intermediate lengths are obtained by padding with a fixed letter; successive unpadded lengths have ratio tending to $2$, preserving a positive lower asymptotic rate.

To implement the outer field, construct $\mathbb{F}_{2^r}$ by finding an irreducible monic polynomial of degree $r$ over $\mathbb{F}_2$ (for example, testing all monic candidates against monic divisors of degree at most $r/2$), which takes time polynomial in $N$. Direct polynomial evaluation requires $O(NK)$ field operations plus $N$ inner-code lookups and $n$ output symbols. Hence setup and single-message encoding run in time polynomial in $n$, completing the proof of Theorem~\ref{thm:main}.
\end{proof}

\section{Discussion}\label{sec:discussion}
The first critical alphabets are $q_t = 8, 14, 23, 33$ for $t = 3, 4, 5, 6$, respectively. Thus the interval $t + 1 \le q \le t^2 - \lceil t/2 \rceil$ consists entirely of zero-rate parameters for odd $t$, whereas for even $t$ its upper endpoint $q = t^2 - t/2$ already admits positive rate. Every alphabet in the complementary interval $t^2 - \lceil t/2 \rceil + 1 \le q < t^2$ admits the polynomial-time encoder of Section~\ref{sec:constructive}.

While Theorem~\ref{thm:main} pinpoints where exponential growth begins, quantitative questions remain on both sides of $q_t$:
\begin{enumerate}
\item \emph{Growth below the threshold:} For $q < q_t$, Lemma~\ref{lem:ramsey} bounds code size independently of $n$ only at prescribed positive relative distance $\delta > 0$, via a Ramsey constant. Determining the maximum growth rate of $M(n,q,t)$ without a minimum-distance constraint would strengthen the zero-rate converse.
\item \emph{Optimal positive rate and tracing complexity:} At $q \ge q_t$, the optimal asymptotic rate remains open. For cardinality bounds, one can improve upon the union bound of Section~\ref{sec:constructive} by sampling $M = \lceil 2 q^{Rn} \rceil$ random words and deleting one word per violating tuple: if for each $1 \le s \le t$ there exists $\lambda_s > 1$ with $q^{sR}\E[\lambda_s^{W_s}] < 1$, then the expected number of violations is $o(M)$, yielding achievable rate $R$. Separately, our concatenated construction guarantees polynomial-time encoding but does not bound the complexity of nearest-neighbor tracing for general $t$.
\end{enumerate}

\section*{Statement of AI use.}
All mathematical ideas except lemmas in Section \ref{sec:converse} are due to the author, who takes full responsibility for the content of the paper. GPT Astra and Gemini were used to polish parts of the text, identify typos, and check the mathematical claims in the paper, as well as to suggest simplifications of some
routine computations.

\end{document}